\documentclass[aps,prl,twocolumn,superscriptaddress,floatfix,nofootinbib,10pt]{revtex4-2}
\usepackage{graphicx,amsmath,amssymb,hyperref}
\usepackage{xcolor}
\newcommand{\E}{\mathrm{e}}
\newcommand{\ii}{\mathrm{i}}
\newcommand{\PV}{\mathrm{PV}\!\!\int}
\begin{document}
\title{Kuramoto synchronization maps Hermitian matrix models to unitary matrix models}
\author{Samuel Kov\'a\v{c}ik}
\author{Patrik Rusn\'ak}
\author{Katar\'ina Magdolenov\'a}
\affiliation{Faculty of Mathematics, Physics and Informatics, Comenius University in Bratislava, Slovakia}
\date{\today}
\begin{abstract}
The stationary Kuramoto model maps Hermitian matrix models to unitary ones: if the natural frequencies follow the eigenvalue density of a Hermitian model with potential $V$, twice the phase follows that of the unitary model with potential $V(\kappa\sin\frac{\varphi}{2})$, $\kappa$ being the mean field. Semicircle frequencies give the Gross--Witten--Wadia model, whose gap fixes the edge of the continuous relaxation spectrum. With noise, the loop equation survives with an operator argument, and the transition becomes a universal crossover. For random-matrix frequencies, the locking threshold has Tracy--Widom fluctuations.
\end{abstract}
\maketitle

\emph{Introduction:} Random matrix models and the Kuramoto model are two well-understood models of collective behavior. In a Hermitian matrix model with weight $\exp[-N\,\mathrm{Tr}\,V(H)]$, the eigenvalues form a Coulomb gas on the line whose large-$N$ density $g$ is fixed by the potential $V$; at Kazakov's multicritical points $g$ vanishes at its edge with a power higher than the generic square root \cite{Kazakov1989,DGZ}. In a unitary matrix model, the eigenvalue gas lives on a circle. The simplest example, the Gross--Witten--Wadia (GWW) model \cite{Gross1980,Wadia1980}, whose action has a single harmonic, has a third-order transition at which a gap opens in the eigenvalue density. Actions with $k$ harmonics can be tuned to a multicritical point of order $k$, with GWW as $k=1$ \cite{PS1990a,PS1990b}. The Kuramoto model \cite{Kuramoto1975,Acebron2005} describes oscillators with natural frequencies drawn from a density $g$ and coupled through their mean field. Above an onset coupling $K_c$, part of the population locks to the mean field, and if $g$ has compact support, the whole population locks above a second coupling $K_L\ge K_c$ \cite{Ermentrout1985,Mirollo2007}.

We show that the stationary state of the Kuramoto model is a map from the first class of matrix models to the second. If the frequency density $g$ is read as the eigenvalue density of a Hermitian model with potential $V$, then the doubled phase $\varphi=2\theta$ has the saddle-point eigenvalue density of the unitary model with potential $V(\kappa\sin\frac{\varphi}{2})$, where $\kappa$ is the amplitude of the mean field [Eqs.~\eqref{eq:saddle} and \eqref{eq:Z}]. Partial locking is the ungapped phase of that model and full locking the gapped phase; the gap opens when the last oscillator locks. Three results follow. (i) Semicircle frequencies give exactly the GWW model, and the second (so-called Daido \cite{Daido1992}) order parameter is its Wilson loop. (ii) The $k$-th multicritical Hermitian density is carried to the $k$-th multicritical unitary point at the full-locking threshold. (iii) For frequencies that are the eigenvalues of a random matrix, the probability of the locked state and the GWW partition function belong to one family of finite-$N$ determinants, and the locking threshold fluctuates with a Tracy--Widom law.

We know of no earlier statement of this map. This work was motivated by the bootstrap study of unitary matrix models in Ref.~\cite{Berenstein2025}. The Ott--Antonsen solution for Lorentzian frequencies \cite{Ott2008} is recovered as the case of a logarithmic potential (End Matter). The nearest work we found promotes the phases to the eigenvalues of a unitary matrix that obeys a matrix differential equation \cite{Novaes2024}; it contains no matrix integral. The map is an identity of one-point densities at $N=\infty$: given the mean field, Kuramoto phases are independent and do not repel. What survives at finite $N$ is made precise below.

\emph{Stationary state:} The Kuramoto model describes the evolution of phases $\dot\theta_i=\omega_i+(K/N)\sum_{j}\sin(\theta_j-\theta_i)$ for $i=1,\dots,N$. Let $r\,\E^{\ii\psi}=N^{-1}\sum_j\E^{\ii\theta_j}$, take $g$ even and $N\to\infty$. In the stationary state $r$ is constant, we may set $\psi=0$, and each oscillator obeys
\begin{equation}\label{eq:single}
\dot\theta=\omega-\kappa\sin\theta,\qquad\kappa=Kr.
\end{equation}
Oscillators with $|\omega|\le\kappa$ lock at $\sin\theta=\omega/\kappa$ with $\cos\theta\ge0$. The others drift, with invariant density proportional to $1/|\omega-\kappa\sin\theta|$. We write $\langle\cdot\rangle_\omega$ for the average over the stationary state of the oscillators with frequency $\omega$: the value at the locked phase if $|\omega|\le\kappa$, the average over the invariant density if $|\omega|>\kappa$. In both cases the moments are powers of one function,
\begin{equation}\label{eq:c}
\langle\E^{\ii n\theta}\rangle_\omega=c(\omega)^n,\qquad c(\omega)=\frac{\ii}{\kappa}\Big[\omega-\sqrt{\omega^2-\kappa^2}\Big],
\end{equation}
where the root has its cut on $[-\kappa,\kappa]$, behaves as $\omega$ at infinity and is taken on the upper side of the cut. Without the index, $\langle\cdot\rangle=\int g(\omega)\,\langle\cdot\rangle_\omega\,d\omega$ is the average over the whole population. The self-consistency condition $r=\int g\,\mathrm{Re}\,c\,d\omega$ gives $K=\kappa/r(\kappa)$, and we use $\kappa$ as the control parameter.

\begin{figure*}[t]
\includegraphics[width=\textwidth]{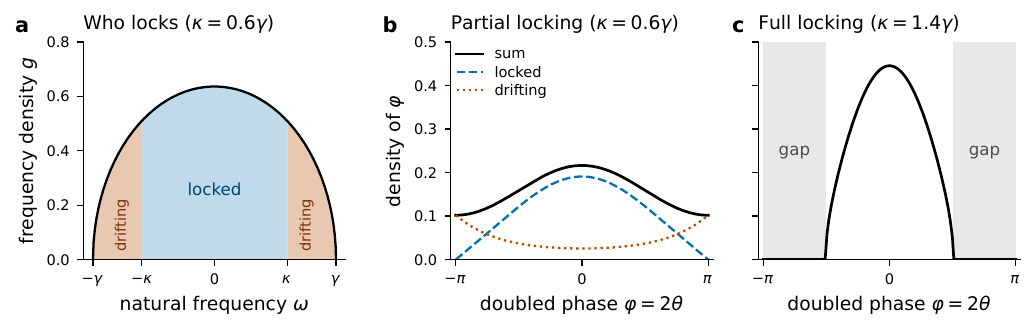}
\caption{How locked and drifting oscillators build the eigenvalue density of the unitary model, for semicircle frequencies. (a) At mean field $\kappa=0.6\gamma$ the oscillators with $|\omega|<\kappa$ lock and those in the tails drift. (b) Density of the doubled phase at this $\kappa$: the locked part, the drifting part, which holds $28.5\%$ of the oscillators, and their sum, the ungapped density of Eq.~\eqref{eq:partial}. (c) At $\kappa=1.4\gamma$ every oscillator is locked, and the density of Eq.~\eqref{eq:locked} has a gap around $\varphi=\pi$.}
\label{fig:parts}
\end{figure*}

\emph{From the line to the circle:} The frequencies have a density $g(\omega)$ on the line, supported on $[-\gamma,\gamma]$. The dynamics~\eqref{eq:single} turns it into a stationary density of the doubled phase $\varphi=2\theta$ on the circle,
\begin{equation}\label{eq:push}
\rho_\kappa(\varphi)=\int g(\omega)\,\big\langle\delta(\varphi-2\theta)\big\rangle_\omega\,d\omega .
\end{equation}
Each locked oscillator contributes a point, each drifting one a smooth density. On the line, $g$ is the saddle-point density of the Hermitian matrix model $\exp[-N\,\mathrm{Tr}\,V(H)]$ whose even potential $V$ follows from $g$ in the large-$N$ limit by
\begin{equation}\label{eq:R}
\PV\frac{g(\omega')\,d\omega'}{\omega-\omega'}=\frac12V'(\omega)\equiv R(\omega).
\end{equation}
Our main result is that $\rho_\kappa$ is a saddle-point density on the circle, in the \emph{same} potential $V$ taken at $\omega=\kappa\sin\frac{\varphi}{2}$: on the support of $\rho_\kappa$,
\begin{equation}\label{eq:saddle}
\PV\rho_\kappa(\varphi')\cot\frac{\varphi-\varphi'}{2}\,d\varphi'=\frac{d}{d\varphi}V\Big(\kappa\sin\frac{\varphi}{2}\Big).
\end{equation}
This is the saddle-point equation of the unitary matrix model
\begin{equation}\label{eq:Z}
Z_\kappa=\int dU\,\exp\Big[-N\,\mathrm{Tr}\,V\Big(\kappa\sin\frac{\Phi}{2}\Big)\Big],\quad U=\E^{\ii\Phi},
\end{equation}
which is a function of $U$ because $V$ is even. In the standard form $\exp[N\sum_{m\ge1}(t_m/m)\,\mathrm{Tr}(U^m+U^{-m})]$ its couplings are
\begin{equation}\label{eq:tm}
t_m(\kappa)=(-1)^{m+1}\sum_{j\ge m}\frac{m}{j}\binom{2j}{j-m}\Big(\frac{\kappa}{2}\Big)^{2j}v_{2j},
\end{equation}
where $R(\omega)=\sum_{j\ge1}v_{2j}\,\omega^{2j-1}$ is the Taylor series of the force.

The two Kuramoto phases are the two phases of the model~\eqref{eq:Z} (Fig.~\ref{fig:parts}). For $\kappa\ge\gamma$ every oscillator is locked and $\rho_\kappa$ is the image of $g$ under $\omega=\kappa\sin\frac{\varphi}{2}$,
\begin{equation}\label{eq:locked}
\rho_\kappa(\varphi)=\frac{\kappa}{2}\cos\frac{\varphi}{2}\;g\Big(\kappa\sin\frac{\varphi}{2}\Big),
\end{equation}
a one-cut density on $|\varphi|\le2\arcsin(\gamma/\kappa)$ with a gap around $\varphi=\pi$. For $\kappa<\gamma$ the drifting oscillators fill the gap [Fig.~\ref{fig:parts}(b)], and
\begin{equation}\label{eq:partial}
\rho_\kappa(\varphi)=\frac{1}{2\pi}\Big[1+2\sum_{m\ge1}t_m(\kappa)\cos m\varphi\Big],
\end{equation}
that is, $\langle\E^{2\ii m\theta}\rangle=t_m(\kappa)$. This is the ungapped phase. The reason is short. A pair of oscillators with frequencies $\pm\omega$ contributes to the left side of Eq.~\eqref{eq:saddle} the kernel
\begin{equation}\label{eq:pair}
\frac{\kappa^2\sin\varphi}{2\big(\kappa^2\sin^2\frac{\varphi}{2}-\omega^2\big)},
\end{equation}
and this is the same function whether the pair is locked or drifts (End Matter). Averaged over $g$ it gives $\kappa\cos\frac{\varphi}{2}\,R(\kappa\sin\frac{\varphi}{2})$, the right side. Equation~\eqref{eq:saddle} thus holds for every even $g$, in both phases; only the explicit sum~\eqref{eq:tm} needs the Taylor series of $R$ to converge up to $\kappa$. For $\kappa<\gamma$ the density fills the circle and is the equilibrium density. For $\kappa\ge\gamma$ it is the equilibrium density if and only if $g$ minimizes the Hermitian energy among densities on $[-\kappa,\kappa]$.

\begin{figure*}[t]
\includegraphics[width=\textwidth]{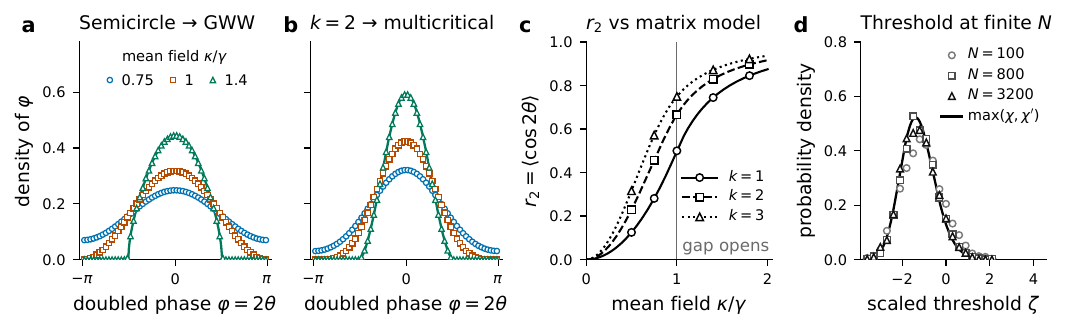}
\caption{(a),(b) Stationary density of the doubled phase $\varphi=2\theta$ for 8000 simulated oscillators (symbols) and eigenvalue density of the unitary matrix model~\eqref{eq:Z} (lines), at three mean fields. (a) Semicircle frequencies: the lines are the GWW densities at $\lambda=2\gamma^2/\kappa^2$. (b) Frequency density $g_2\propto(\gamma^2-\omega^2)^{3/2}$: at $\kappa=\gamma$ the line is proportional to $\cos^4\frac{\varphi}{2}$, the second multicritical point; at $\kappa=1.4\gamma$ it is a saddle point but not the equilibrium density (see text). (c) Order parameter $r_2$ for $g_k$, $k=1,2,3$: simulation (symbols) and matrix model (lines), $t^{(k)}_1(\kappa)$ of Eq.~\eqref{eq:tmk} below $\kappa=\gamma$ and $1-\gamma^2/[(k+1)\kappa^2]$ above; for $k=1$ the line is the GWW Wilson loop. (d) Distribution of the scaled locking threshold $\zeta=4N^{2/3}(K_L^N/K_L-1)$ for GUE frequencies, 4000 samples for each $N$, and the density of the larger of two independent Tracy--Widom variables (line).}
\label{fig:1}
\end{figure*}

\emph{Semicircle and the GWW model:} For the semicircle $g=2\sqrt{\gamma^2-\omega^2}/\pi\gamma^2$ the potential is Gaussian, $V=2\omega^2/\gamma^2$, so $V(\kappa\sin\frac{\varphi}{2})=(\kappa^2/\gamma^2)(1-\cos\varphi)$ and Eq.~\eqref{eq:Z} is the GWW model with action $(N/\lambda)\,\mathrm{Tr}(U+U^\dagger)$ at
\begin{equation}\label{eq:lambda}
\lambda=\frac{2\gamma^2}{\kappa^2}.
\end{equation}
Only $t_1=1/\lambda$ is nonzero. Partial locking is the ungapped phase $\lambda>2$ with density $(1+\frac{2}{\lambda}\cos\varphi)/2\pi$, and full locking is the gapped phase, where Eq.~\eqref{eq:locked} reproduces the GWW density $(2/\pi\lambda)\cos\frac{\varphi}{2}\,(\frac{\lambda}{2}-\sin^2\frac{\varphi}{2})^{1/2}$ [Fig.~\ref{fig:1}(a)]. The Daido order parameter $r_2=\langle\cos2\theta\rangle$ is the Wilson loop,
\begin{equation}\label{eq:W}
r_2=W(\lambda)=\begin{cases}1/\lambda, & \lambda\ge2,\\ 1-\lambda/4, & \lambda\le2,\end{cases}
\end{equation}
and the third-order GWW transition appears as a jump of $d^2r_2/d\kappa^2$ by $-4/\gamma^2$ at $\kappa=\gamma$, where the last oscillator locks [Fig.~\ref{fig:1}(c)]. In terms of the coupling $K=\kappa/r(\kappa)$, with $r=\langle\cos\theta\rangle$, partial locking sets in at $K_c=\gamma$ and the gap opens at $K_L=3\pi\gamma/8$, where $r=8/3\pi$. Since $\kappa(K)$ is itself singular there, the finite jump in $\kappa$ becomes a logarithm in $K$, $d^2r_2/dK^2\simeq6K_L^{-2}\ln|K/K_L-1|$. The semicircle is the only density that gives GWW: Eq.~\eqref{eq:locked} is invertible, so a gapped GWW density at one value of $\kappa$ fixes $g$, and a single harmonic in Eq.~\eqref{eq:partial} over a range of $\kappa$ forces $v_{2j}=0$ for $j\ge2$.

\emph{Multicritical points:} If $V$ is a polynomial of degree $2k$, Eq.~\eqref{eq:tm} gives $t_m=0$ for $m>k$: a Hermitian model of degree $2k$ maps to a unitary model with $k$ couplings. The densities
\begin{equation}\label{eq:gk}
g_k(\omega)\propto(\gamma^2-\omega^2)^{k-1/2}
\end{equation}
are those of the $k$-th multicritical point of the Hermitian one-matrix model with even potential, where $k-1$ extra zeros of the density sit at each end of the cut \cite{Kazakov1989,DGZ}. For them Eq.~\eqref{eq:tm} becomes
\begin{equation}\label{eq:tmk}
t^{(k)}_m=\sum_{j=m}^{k}\frac{(-1)^{j-m}\,m\,(j-1)!\,k!}{(j-m)!\,(j+m)!\,(k-j)!}\Big(\frac{\kappa}{\gamma}\Big)^{2j}.
\end{equation}
At $\kappa=\gamma$ the density~\eqref{eq:locked} is proportional to $\cos^{2k}\frac{\varphi}{2}$, which vanishes as $(\pi-\varphi)^{2k}$ where the gap opens, and
\begin{equation}\label{eq:crit}
t^{(k)}_m(\gamma)=\binom{2k}{k-m}\Big/\binom{2k}{k}.
\end{equation}
These are the couplings of the $k$-th multicritical unitary matrix model of Periwal and Shevitz \cite{PS1990a,PS1990b} at its critical point, in the form given by Betea, Bouttier and Walsh \cite{BBW2024}. The Kuramoto model therefore carries the $k$-th multicritical Hermitian density to the $k$-th multicritical unitary point at the moment the last oscillator locks [Fig.~\ref{fig:1}(b)]; $k=1$ is the semicircle and GWW. Reference \cite{BBW2024} notes that the densities of the two hierarchies vanish with different exponents and does not expect a common universality class. The map relates the exponents: near the edge $\gamma-|\omega|\propto(\pi-|\varphi|)^2$, so $k-\frac12$ doubles to $2k-1$, and the Jacobian adds one, giving $2k$.

As $\kappa$ grows, all $k$ couplings change together and reach the multicritical point at $\kappa=\gamma$. With $x=(\kappa/\gamma)^2$, Eq.~\eqref{eq:tmk} at $m=1$ sums to
\begin{equation}\label{eq:jump}
t^{(k)}_1-\Big[1-\frac{1}{(k+1)x}\Big]=\frac{(1-x)^{k+1}}{(k+1)x},
\end{equation}
where the bracket is the locked value of $r_2$. So $r_2(\kappa)$ has $k$ continuous derivatives at full locking and the $(k+1)$th jumps [Fig.~\ref{fig:1}(c)]. For even $k$ the effective potential of the Hermitian model falls beyond the edge of the cut. For $\kappa>\gamma$ Eq.~\eqref{eq:locked} still describes the oscillators, but it is then a saddle point of the model~\eqref{eq:Z} and not its equilibrium density. Up to and including $\kappa=\gamma$ there is no gap, and the identification of the critical point stands.

Simulations of 8000 oscillators confirm Eqs.~\eqref{eq:locked} and \eqref{eq:partial} for $k=1,2,3$ [Fig.~\ref{fig:1}(a)--(c) and End Matter].

\emph{Relaxation and stability:} The map also describes the approach to the stationary state. The model is a gradient flow, and for $\kappa>\gamma$ the linearization about the locked state has the continuous spectrum $s=-\sqrt{\kappa^2-\omega^2}$, $|\omega|\le\gamma$ \cite{Mirollo2005}, the rotation mode $s=0$ and at most one discrete mode above the continuum. In the variable of the unitary model,
\begin{equation}\label{eq:gap}
s=-\kappa\cos\frac{\varphi}{2},\qquad\Delta_{\rm c}=\sqrt{\kappa^{2}-\gamma^{2}}=\kappa\sin\frac{W}{4}:
\end{equation}
the rates of the continuum are distributed as the eigenvalues of the model~\eqref{eq:Z}, and the width $W=4\arccos(\gamma/\kappa)$ of the empty arc around $\varphi=\pi$ fixes the edge $\Delta_{\rm c}$ of the continuum. The discrete mode, a perturbation of the amplitude $r$, is the root of $1=K\chi(s)$ with $\chi(s)=\int\rho_\kappa\sin^2\!\frac{\varphi}{2}\,(s+\kappa\cos\frac{\varphi}{2})^{-1}d\varphi$, again a property of $\rho_\kappa$. For the semicircle it exists only for $\kappa>1.058\gamma$. Near full locking, the slowest rate is therefore $\Delta_{\rm c}\simeq2\gamma[(K-K_L)/K_L]^{1/2}$; deeper in the locked phase, the discrete mode is slower, by $3\%$ at $\kappa=1.4\gamma$. In the ungapped phase, the state is neutrally stable and relaxes by phase mixing \cite{Mirollo2007}.

\begin{figure}[t]
\includegraphics[width=0.82\columnwidth]{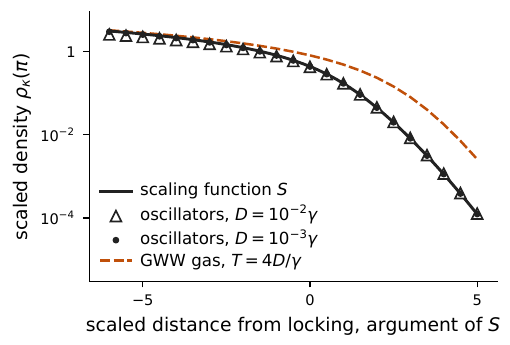}
\caption{Semicircle frequencies with noise. Density of the doubled phase at $\varphi=\pi$, in units of $(2^{2/3}/\pi)(D/\gamma)^{2/3}$, against the argument of $S$ in Eq.~\eqref{eq:cross}: exact noisy moments at two noise strengths (symbols), the scaling function $S$ (line), and the GWW eigenvalue gas at temperature $T=4D/\gamma$ for $D=10^{-3}\gamma$ (dashed).}
\label{fig:2}
\end{figure}

\emph{Noise:} Let every oscillator also feel a white noise, $\dot\theta=\omega-\kappa\sin\theta+\sqrt{2D}\,\xi(t)$. The stationary moments $z_n=\langle\E^{\ii n\theta}\rangle_\omega$ obey $\frac{\kappa}{2}(z_{n-1}-z_{n+1})=(Dn-\ii\omega)z_n$ and are ratios of Bessel functions, $z_n=I_{n-\ii\omega/D}(\kappa/D)/I_{-\ii\omega/D}(\kappa/D)$, as for a Josephson junction with thermal noise \cite{Risken}. At $\omega=0$ this is the recursion bootstrapped in Ref.~\cite{Berenstein2025}, with $\beta=\kappa/D$. For $D>0$, positivity of the Toeplitz matrix $[z_{i-j}]$ alone selects the solution at every $\omega$; this bootstrap of the noisy model is presented in Ref.~\cite{InPrep}. On the sequence $z=(z_n)_{n\ge1}$ the recurrence is a resolvent, $z=\frac{\ii\kappa}{2}(\omega-H_D)^{-1}e_1$, and the population moments $Z_n=\int g\,z_n\,d\omega$ are
\begin{equation}\label{eq:noise}
Z=-\frac{\ii\kappa}{2}\,G(H_D)\,e_1,\qquad H_D=\kappa\sin\theta+D\,\partial_\theta,
\end{equation}
where $G(z)=\int g(\omega)\,d\omega/(z-\omega)$ is the resolvent of the Hermitian model and $H_D$ acts on $\sum_{n\ge1}z_n\E^{-\ii n\theta}$ (End Matter). At $D=0$ the spectral measure of $H_0$ is a semicircle of radius $\kappa$, and Eq.~\eqref{eq:noise} contains both the self-consistency condition and Eq.~\eqref{eq:tm}. For $D>0$ the loop equation of the Hermitian model, $G^2-V'G+P=0$ with a polynomial $P$, holds with its argument replaced by $H_D$: noise turns the substitution $\omega=\kappa\sin\theta$ of a locked oscillator into an operator, with $D$ in the place of $\hbar$. For the semicircle noise raises the onset from $K_c=\gamma$ to $K_c=D+\sqrt{D^2+\gamma^2}$, the known result \cite{Sakaguchi1988,Strogatz1991}.

Noise causes a nonzero probability of any oscillator to drift, so every oscillator has a positive density at every phase, $\theta=\pi/2$ included; the density of $\varphi$ is positive at $\varphi=\pi$. Therefore, the gap never opens, and the unitary model is always ungapped, with all couplings $t_m=Z_{2m}$ switched on. The noise is not equal to the thermal noise of the GWW eigenvalue gas at a temperature $T$: already the first-order corrections differ, whatever the relation between $T$ and $D$ (End Matter). Due to noise, the transition becomes a crossover,
\begin{equation}\label{eq:cross}
\rho_\kappa(\pi)\simeq\frac{2^{2/3}}{\pi}\Big(\frac{D}{\gamma}\Big)^{2/3}S\Big(\frac{2^{1/3}(\kappa-\gamma)}{\gamma^{1/3}D^{2/3}}\Big),
\end{equation}
with a scaling function $S$ fixed by the saddle-node normal form with noise \cite{Lindner2003}, $S(0)=0.4411$ (Fig.~\ref{fig:2}). The GWW gas has a different scaling function, even at the temperature $T=4D/\gamma$, where the tunneling exponents of the two systems agree near the transition. The noisy states are linearly stable at all points tested (End Matter).

\emph{Finite $N$:} Part of the map survives at finite $N$. Let the frequencies be the eigenvalues of a matrix from the Gaussian unitary ensemble (GUE) with weight $\exp[-N\,\mathrm{Tr}\,V(H)]$, $V=2\omega^2/\gamma^2$. At a prescribed mean field $\kappa$ a locked configuration exists if and only if $\max_i|\omega_i|\le\kappa$, and then the phases $\varphi_i=2\arcsin(\omega_i/\kappa)$ have the joint density
\begin{equation}\label{eq:joint}
\prod_{i<j}\Big(\sin\frac{\varphi_i}{2}-\sin\frac{\varphi_j}{2}\Big)^{2}\prod_i\cos\frac{\varphi_i}{2}\,\E^{(2N/\lambda)\cos\varphi_i},
\end{equation}
with $\lambda$ of Eq.~\eqref{eq:lambda}, to be compared with $\prod_{i<j}|\E^{\ii\varphi_i}-\E^{\ii\varphi_j}|^2\prod_i\E^{(2N/\lambda)\cos\varphi_i}$ for GWW. The one-body weights agree, which is the density map again. The two-body factors differ by $\cos\frac{\varphi_i+\varphi_j}{4}/\cos\frac{\varphi_i-\varphi_j}{4}$, smooth and positive away from $\varphi=\pm\pi$. The local repulsion is the same, but phases near $+\pi$ and $-\pi$, neighbors on the circle, come from opposite ends of the frequency spectrum and do not repel: the circle is cut at $\varphi=\pi$. The probability $P_N(\kappa)$ of the locked event and the GWW partition function are Hankel determinants of one family, which differ only in an exponent at the wall $\sin^2\frac{\varphi}{2}=1$ (End Matter), with Tracy--Widom limits in the window $|\kappa-\gamma|\sim N^{-2/3}$. As the two GUE edges are asymptotically independent \cite{Bornemann2010}, $P_N\to F_2(s)^2$ with $s=2N^{2/3}(\kappa/\gamma-1)$ and $F_2$ the Tracy--Widom distribution function \cite{TW1994}, while $\E^{-N^2/\lambda^2}Z^{\rm GWW}_N\to F_2(s')$ with $s'\simeq-2^{1/3}s$ \cite{Gessel1990,Baik1999}. The models share one family of determinants and one scaling window, but not one scaling function: two independent edges against one gap.

In practice, the coupling $K$ is fixed and not the mean field. The threshold is again set by the fastest oscillator. A fully locked population rotates at the mean of its frequencies, so we measure all frequencies from this mean. For the GUE the mean is only of order $\gamma/N$, much smaller than the fluctuations of the largest frequency, which are of order $\gamma N^{-2/3}$. For $N$ centered frequencies with $\omega_{\max}=\max_i|\omega_i|$, the fully locked state exists for $K\ge K_L^N$ \cite{Mirollo2005,OttinoLoffler2016},
\begin{equation}\label{eq:KLN}
K_L^{N}=\min_{u\ge\omega_{\max}}\frac{u}{f(u)},\quad f(u)=\frac1N\sum_{i=1}^{N}\sqrt{1-\frac{\omega_i^{2}}{u^{2}}}.
\end{equation}
The threshold is a fold, absent at $N=\infty$: a stable and an unstable locked state merge before the fastest oscillator reaches $\theta=\pi/2$. For GUE frequencies
\begin{equation}\label{eq:TW}
K_L^{N}=K_L\Big[1+\tfrac14N^{-2/3}\max(\chi,\chi')\Big]+\dots,
\end{equation}
where $\chi$ and $\chi'$ are independent Tracy--Widom ($\beta=2$) variables, one for each edge. The rigidity of the GUE spectrum \cite{Erdos2012} proves this limit law (End Matter). The approach to it is slow, because the bulk adds a Gaussian term that we estimate to be of relative order $1/N$, that is, $N^{-1/3}$ relative to the Tracy--Widom term: the Kolmogorov distance between $\zeta=4N^{2/3}(K_L^N/K_L-1)$ and $\max(\chi,\chi')$ falls from $0.110$ at $N=100$ to $0.026$ at $N=3200$ (4000 GUE spectra each) [Fig.~\ref{fig:1}(d)].

\emph{Discussion:} The map is exact for one-point densities at a given mean field, in both phases and for every even $g$. It is not an equivalence of measures: at $N=\infty$ the phases are independent, and for random-matrix frequencies the locked phases form the ensemble~\eqref{eq:joint}, which has the GWW weight and local repulsion but an open boundary at $\varphi=\pi$. We derive no free energy for the oscillators. Some potentials give bimodal $g$, for which the branch folds and other states compete, and we make no claim there.

Two questions are open. We do not know a matrix integral whose loop equation has the operator form of Eq.~\eqref{eq:noise}; the replacement $\omega\to\kappa\sin\theta+D\,\partial_\theta$ resembles a quantized spectral curve. And one can ask which matrix models, if any, correspond to oscillators valued in a non-Abelian group \cite{Lohe2009}, or to the orthogonal and symplectic groups, whose eigenvalues come in pairs $\pm\varphi$.

\emph{Acknowledgments:} This work was supported by VEGA 1/0604/26 ``Quantum structures of space-time'' and by the COST Actions CA23130 ``Bridging high and low energies in search of quantum gravity'' and CA21109 ``Cartan geometry, Lie, Integrable Systems, quantum group Theories for Applications''.

\emph{Data availability:} The codes that generate the data supporting the findings of this article are openly available \cite{Code}.

\emph{AI use disclosure:} AI models (Claude Opus~5.6 and Claude Fable~5.2, Anthropic) were used for derivations, code, figures, the literature search and drafting the text. The authors directed the work, checked the derivations and the numerical results, and take full responsibility for the paper.

\appendix
\raggedbottom
\section*{End Matter}
\setcounter{equation}{0}
\renewcommand{\theequation}{A\arabic{equation}}

\emph{Appendix A: Why the map holds.} 

\emph{The pair kernel:} Let $x=\kappa\sin\frac{\varphi}{2}$ and take two oscillators with frequencies $\pm\omega$, $\omega>0$, each of weight $\frac12$. If $\omega<\kappa$ they are locked at $\varphi=\pm\alpha$ with $\kappa\sin\frac{\alpha}{2}=\omega$; if $\omega>\kappa$ they drift, with moments $\langle\E^{\ii m\varphi}\rangle=(-a^2)^m$, $a=(\omega-\sqrt{\omega^2-\kappa^2})/\kappa$, by Eq.~\eqref{eq:c}. As the cotangent kernel turns $\cos m\varphi$ into $\sin m\varphi$, the two cases contribute to the left side of Eq.~\eqref{eq:saddle}
\begin{equation}
\begin{aligned}
\frac12\Big[\cot\frac{\varphi-\alpha}{2}+\cot\frac{\varphi+\alpha}{2}\Big]&=\frac{\sin\varphi}{\cos\alpha-\cos\varphi},\\
2\sum_{m\ge1}(-a^2)^m\sin m\varphi&=\frac{-2a^2\sin\varphi}{1+2a^2\cos\varphi+a^4}.
\end{aligned}
\end{equation}
Both equal the kernel~\eqref{eq:pair}, the second because $a+a^{-1}=2\omega/\kappa$. Since $\kappa^2\sin\varphi=2x\,\kappa\cos\frac{\varphi}{2}$, the average over $g$ is $\kappa\cos\frac{\varphi}{2}\,\PV g(\omega)\,d\omega/(x-\omega)=\kappa\cos\frac{\varphi}{2}\,R(x)$, the right side of Eq.~\eqref{eq:saddle}. This needs only that $g$ is even and regular enough inside its support for the principal value to exist (H\"older continuity suffices); no analyticity is required.

\emph{Couplings:} With $V(\omega)=\sum_jv_{2j}\omega^{2j}/j$ and the Fourier series of $\sin^{2j}\frac{\varphi}{2}$, the coefficient of $\cos m\varphi$ in $-V(\kappa\sin\frac{\varphi}{2})$ is $2t_m/m$ with $t_m$ of Eq.~\eqref{eq:tm}. The right side of Eq.~\eqref{eq:saddle} is then $2\sum_mt_m\sin m\varphi$, which gives the density~\eqref{eq:partial}. We checked Eq.~\eqref{eq:tm} by direct quadrature over locked and drifting oscillators for quartic potentials, for $g\propto(1-\omega^2)^\alpha$ with $0\le\alpha\le\frac72$ and for the Lorentzian, to 12 digits or better.

\emph{Equilibrium:} Since $|\E^{\ii\varphi}-\E^{\ii\varphi'}||\E^{\ii\varphi}-\E^{-\ii\varphi'}|=4|x^2-x'^2|/\kappa^2$ with $x'=\kappa\sin\frac{\varphi'}{2}$, the energy of an even density on the circle equals, up to a constant, the Hermitian energy of its image on $[-\kappa,\kappa]$, so the two minimization problems coincide.

\emph{Lorentzian frequencies:} For $g=(\gamma/\pi)/(\omega^2+\gamma^2)$ the support is unbounded, so some oscillators always drift and Eq.~\eqref{eq:partial} holds for all $\kappa$. Here $R=\omega/(\omega^2+\gamma^2)$, and the residue at $\omega=\ii\gamma$ gives $t_m=r^{2m}$ with $r=(\sqrt{\gamma^2+\kappa^2}-\gamma)/\kappa$. The Poisson kernel of Ott and Antonsen \cite{Ott2008} is thus the equilibrium measure on the circle of the potential $\ln(\gamma^2+\kappa^2\sin^2\frac{\varphi}{2})$.

\emph{Uniqueness of the branch:} The branch of stationary states has no fold for even unimodal $g$: since $r=\frac{\pi\kappa}{2}\int g\,\sigma_\kappa\,d\omega$ with $\sigma_\kappa$ the semicircle of radius $\kappa$, the coupling $K=\kappa/r$ increases with $\kappa$ whenever $g$ decreases with $|\omega|$.

\emph{Appendix B: Finite $N$.} 

For GUE frequencies, the locked state exists at mean field $\kappa$ when all eigenvalues lie in $[-\kappa,\kappa]$. In the variable $y=\sin^2\frac{\varphi}{2}=\omega^2/\kappa^2$ the probability $P_N(\kappa)$ of this event and the GWW partition function are built from the same Hankel determinants,
\begin{equation}
H_n(a,b)=\det\Big[\int_0^1y^{\,i+j+a}(1-y)^{b}\,\E^{-4Ny/\lambda}\,dy\Big]_{i,j=0}^{n-1}.
\end{equation}
For $N=2n$,
\begin{equation}
\begin{aligned}
P_N&\propto H_n(-\tfrac12,0)\,H_n(\tfrac12,0),\\
Z^{\rm GWW}_N&\propto H_n(-\tfrac12,\tfrac12)\,H_n(\tfrac12,-\tfrac12),
\end{aligned}
\end{equation}
where the factors left out are explicit and smooth in $\lambda$, and odd $N$ is similar \cite{DIK2011}. The two models differ only in the exponent $b$ at the wall $y=1$, that is, at $\varphi=\pi$. Numerically, they hold to 15 digits, the first for $N=3,4,5$ and the second for $N=2,\dots,7$. At $N=64$ and $s=0$ the exact values are $P_N=0.9407$ against $F_2(0)^2=0.9397$, and $\E^{-N^2/\lambda^2}Z_N=0.9706$ against $F_2(0)=0.9694$.

\emph{Appendix C: Locking threshold.}

Let $F_N$ and $F$ be the distribution functions of the centered GUE sample and of the semicircle, and $r(u)=\int(1-\omega^2/u^2)_+^{1/2}dF$. Rigidity \cite{Erdos2012} and the $O(\gamma/N)$ shift of the mean give $\sup|F_N-F|=O(N^{-1+\eta})$ for every $\eta>0$, with probability tending to one. The integrand has total variation 2 in $\omega$, so integration by parts gives $|f(u)-r(u)|\le2\sup|F_N-F|$ uniformly in $u\ge\omega_{\max}$. The minimum lies at $u<2\gamma$, as $u/f(u)\ge u$ and $K_L<2\gamma$, and there $r$ is bounded away from zero. Since $K_\infty(u)=u/r(u)$ increases with $u$,
\begin{equation}\label{eq:proof}
K_L^N=K_\infty(\omega_{\max})+o(\gamma N^{-2/3}).
\end{equation}
With $\omega_{\max}=\gamma[1+\frac12N^{-2/3}\max(\chi,\chi')]$ to this order and $d\ln K_\infty/d\ln u=\frac12$ at $u=\gamma$, this is Eq.~\eqref{eq:TW}. For independent frequencies drawn from the semicircle, bulk fluctuations of order $N^{-1/2}$ dominate instead, and for independent Gaussian frequencies the threshold is set by extreme values \cite{Bronski2012,Bronski2021}. The spectra of Fig.~\ref{fig:1}(d) were drawn from the tridiagonal model of Ref.~\cite{Dumitriu2002} and centered.

\emph{Appendix D: Simulations.}

We tested Eqs.~\eqref{eq:locked} and \eqref{eq:partial} by integrating the equations of motion for 8000 oscillators with frequencies at the quantiles of $g_k$, for $k=1,2,3$ and $\kappa/\gamma=0.5$, $0.75$, $1$, $1.4$, $1.8$ [Fig.~\ref{fig:1}(a)--(c)]. Over these 15 runs, the first four harmonics of $\varphi$ deviate from the prediction by at most $5.4\times10^{-5}$, and the Kolmogorov distance between the distribution of $\varphi$ and $\rho_\kappa$ is at most $6.3\times10^{-5}$. The runs of Fig.~\ref{fig:1}(a)--(c) used fourth-order Runge--Kutta (step $0.05$, $\gamma=1$) at $K=\kappa/r(\kappa)$; phases relative to the mean phase were recorded every 10 steps from time 3000 to 4500, and $r$ agrees with the prediction within $1.1\times10^{-4}$. Runs with noise used a stochastic Heun scheme (step $0.01$).

\emph{Appendix E: Noise.}

\emph{Operator form:} In Eq.~\eqref{eq:noise}, $e_1=(1,0,\dots)$ and $(H_Dz)_n=\frac{\ii\kappa}{2}(z_{n-1}-z_{n+1})-\ii Dn\,z_n$ with $z_0\equiv0$, which is $\kappa\sin\theta+D\,\partial_\theta$ on the Fourier series $\sum_{n\ge1}z_n\E^{-\ii n\theta}$. For semicircle frequencies, with $\mathcal L=\ii H_D$,
\begin{equation}
Z=\frac{\kappa}{\gamma^{2}}\Big[\big(\mathcal L^{2}+\gamma^{2}\big)^{1/2}-\mathcal L\Big]e_1,
\end{equation}
in agreement with quadrature of the Bessel ratios to 14 digits.

\emph{Noise is not a temperature:} The moments of the GWW eigenvalue gas at temperature $T$ obey $\frac1\lambda(u_{n-1}-u_{n+1})=Tn\,u_n+\sum_{k=1}^{n}u_ku_{n-k}$; the quadratic term is the mutual repulsion, which the oscillators lack. At small $\kappa$ the first-order corrections to $t_3$ and $t_2$ have the ratio $-\frac{21}{80}\kappa^2/\gamma^2$ for the oscillators and $-\frac12\kappa^2/\gamma^2$ for the gas, whatever the relation between $T$ and $D$.

\emph{Crossover:} Near $\kappa=\gamma$ an oscillator close to the edge of the frequency band passes a saddle-node bottleneck at $\varphi=\pi$, in scaled variables $\dot x=x^2-\beta$ plus noise. Adding the densities at the bottleneck over the square-root edge of the semicircle gives $S(x)=\int_x^\infty\sqrt{\beta-x}\,q(\beta)\,d\beta$ with $q(\beta)=\int_0^\infty\E^{\beta u-u^3/3}du\,/\,\pi^2[\mathrm{Ai}^2(\beta)+\mathrm{Bi}^2(\beta)]$. The exact density at $D=10^{-3}\gamma$ follows Eq.~\eqref{eq:cross} within $3\%$ for $-4\le x\le2$. More details are given in Ref.~\cite{InPrep}.

\emph{Stability:} Counting the zeros of the dispersion relation in the right half-plane by the argument principle (Nyquist test) at 24 points, with $\kappa/\gamma$ from $0.1$ to $2.5$ and $D/\gamma$ from $0.02$ to $0.5$, we find no growing mode of the linearized moment equations. Simulations of $20\,000$ oscillators at six points reproduce $Z_1,\dots,Z_8$ within $0.002$. After a $4.5\%$ quench of $K$ into $\kappa=0.6\gamma$, $D=0.2\gamma$, $40\,000$ oscillators relax at a rate between $0.099\gamma$ and $0.104\gamma$, depending on where the fit starts; predicted is $0.1054\gamma$.

\end{document}